\documentclass[10pt,twocolumn,twoside]{article}
\usepackage[T1]{fontenc}
\usepackage[utf8]{inputenc}
\usepackage[letterpaper,top=2.4cm,bottom=2.0cm,left=1.8cm,right=1.8cm,columnsep=0.8cm,headsep=0.6cm]{geometry}
\usepackage{amsmath}
\usepackage{newtxtext,newtxmath}
\usepackage{microtype}
\usepackage{graphicx}
\usepackage{booktabs}
\usepackage{array}
\usepackage[round,authoryear]{natbib}
\usepackage{caption}
\usepackage{titlesec}
\usepackage{fancyhdr}
\usepackage[colorlinks=true,linkcolor=blue,citecolor=blue,urlcolor=blue]{hyperref}

\hypersetup{pdftitle={The nearest black hole in interstellar gas of measured density},pdfauthor={Yu Wang}}
\setcitestyle{aysep={}}

\titleformat{\section}{\normalfont\normalsize\filcenter}{\thesection.}{0.5em}{\MakeUppercase}
\titleformat{\subsection}{\normalfont\normalsize\itshape\filcenter}{\thesubsection.}{0.5em}{}
\titlespacing*{\section}{0pt}{2.4ex plus 0.8ex minus 0.2ex}{1.2ex plus 0.2ex}
\titlespacing*{\subsection}{0pt}{2.0ex plus 0.6ex minus 0.2ex}{0.9ex plus 0.2ex}

\fancypagestyle{plain}{\fancyhf{}}

\renewcommand{\toprule}{\specialrule{0.4pt}{0pt}{1.5pt}\specialrule{0.4pt}{0pt}{3pt}}
\renewcommand{\bottomrule}{\specialrule{0.4pt}{3pt}{0pt}}
\newcommand{\grouprow}[2]{\multicolumn{#1}{@{}l}{\textit{#2}}}
\newcommand{\tablefoot}[1]{\par\vspace{4pt}\parbox{\hsize}{\footnotesize\textsc{Note}---#1}}

\let\oldappendix\appendix
\renewcommand{\appendix}{\oldappendix
  \counterwithin{figure}{section}\counterwithin{table}{section}\counterwithin{equation}{section}
  \renewcommand{\thefigure}{\thesection\arabic{figure}}\renewcommand{\thetable}{\thesection\arabic{table}}
  \renewcommand{\theequation}{\thesection\arabic{equation}}
  \begin{center}APPENDIX\end{center}}

\begin{document}

\twocolumn[
\thispagestyle{plain}
\begin{center}
\vspace*{0.3em}
{\large\bfseries The nearest black hole in interstellar gas of measured density\par}
\vspace{1.0em}
{\normalsize\textsc{Yu Wang}$^{1,2,3,4}$\par}
\vspace{0.6em}
{\small\itshape
$^{1}$ICRA - Dipartimento di Fisica, Sapienza Universit\`a di Roma, Piazzale Aldo Moro 5, I-00185 Roma, Italy\\
$^{2}$ICRANet, Piazza della Repubblica 10, 65122 Pescara, Italy\\
$^{3}$INAF -- Osservatorio Astronomico d'Abruzzo, Via M. Maggini snc, I-64100 Teramo, Italy\\
$^{4}$Marcel Grossmann Center, Brickell Avenue 701, Miami, FL 33131, USA\par}
\vspace{0.4em}
{\small \href{mailto:yu.wang@icranet.org}{yu.wang@icranet.org}\par}
\vspace{1.2em}
{\normalsize ABSTRACT\par}
\vspace{0.4em}
\begin{minipage}{0.88\textwidth}
\normalsize\hspace*{1.2em}The Milky Way contains about a hundred million stellar-mass black holes, and most of them have no companion that feeds them. Such a black hole can emit light only by accreting interstellar gas, and this emission has never been detected. Predictions of its luminosity differ by many orders of magnitude, because neither the density of the gas around a black hole nor the fraction of it that reaches the horizon is known. At Gaia BH27, the nearest known black hole, the density can be measured. Three-dimensional dust maps give $n_{\rm H}=0.13$~cm$^{-3}$ (95\% range 0.03--0.23) at its distance of 129~pc. We follow this gas from the interstellar medium to the event horizon with magnetohydrodynamic simulations at the measured speed and magnetic field, continued in general relativity close to the black hole. The black hole captures a quarter of the Bondi--Hoyle--Lyttleton rate, but most of the captured gas flows out again, and only 0.6\% (95\% range 0.1--2.9\%) of that rate reaches the horizon. The radio flux of the resulting hot accretion flow is about one order of magnitude below the limit that the next-generation Very Large Array (ngVLA) reaches in 100~h. Black holes that are nearer than Gaia BH27 or lie in denser gas are easier to detect. We estimate that the ngVLA can detect tens of them within 100~pc if their positions are known.

\vspace{0.7em}
\end{minipage}
\end{center}
\vspace{1.6em}
]

\section{Introduction}\label{sec:intro}

The Milky Way contains about a hundred million stellar-mass black holes, a number inferred from the stars massive enough to form them \citep{2002MNRAS.334..553A}. Fewer than a hundred are known, most of them in binaries where a close companion supplies gas. A black hole without such a companion can emit light only by accreting interstellar gas, and this emission has never been detected.

Predictions of the luminosity of black holes accreting interstellar gas differ by many orders of magnitude \citep{2002MNRAS.334..553A,2018MNRAS.477..791T,2021ApJ...922L..15K,2025A&A...700A..49M,2026arXiv261224273L}. They depend on the density of the gas around the black hole, which ranges from $3\times10^{-3}$~cm$^{-3}$ in the hot phase of the interstellar medium (ISM) to more than $10^{2}$~cm$^{-3}$ in molecular clouds \citep{2001RvMP...73.1031F}, and on the fraction of the captured gas that reaches the horizon.

Gaia BH27 \citep{2026arXiv261205617E} is the nearest known black hole. At its distance of 129~pc, three-dimensional dust maps resolve the gas on scales of a few parsecs \citep{2024A&A...685A..82E}, so the density around it can be measured. Its companion is a massive, magnetic white dwarf that has no wind and supplies no gas. The 16-yr astrometric orbit gives the mass of the black hole, $M=8.8\,M_\odot$.

In this paper we measure the density, speed and magnetic field of the gas that Gaia BH27 meets (Section~\ref{sec:fuel}), simulate its inflow down to the horizon (Section~\ref{sec:horizon}) and predict the emission (Section~\ref{sec:signal}). We find that about one hundredth of the Bondi--Hoyle--Lyttleton rate or less reaches the horizon of BH27, which agrees with the non-detections so far. Many other black holes are nearer or lie in denser gas, the next generation detector ngVLA can detect tens of them (Section~\ref{sec:near}). Such detections would reveal a hidden population of isolated black holes and provide the first direct measurements of accretion efficiency in isolated stellar-mass black holes (Section~\ref{sec:discussion}). Technical details are given in the appendices.

\begin{figure*}
\centering
\includegraphics[width=\textwidth]{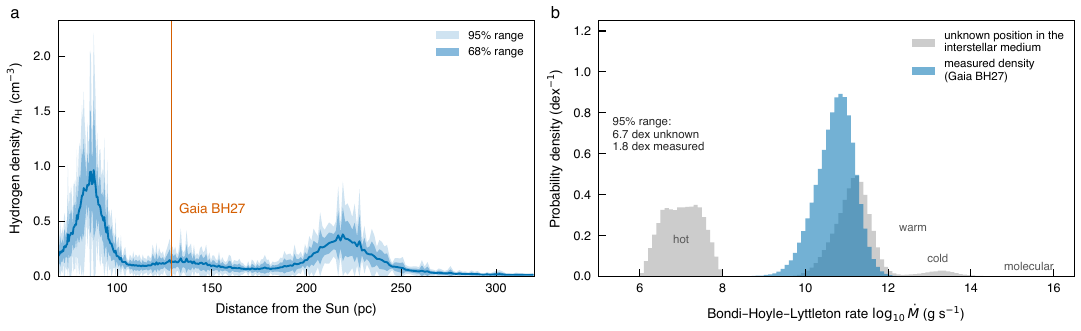}
\caption{Gas at Gaia BH27. (a) Hydrogen density along the sight line from the three-dimensional dust map \citep{2024A&A...685A..82E} (blue: posterior median, 68\% and 95\% ranges); Gaia BH27 (vertical line) sits in warm gas with $n_{\rm H}=0.13$~cm$^{-3}$. (b) Bondi--Hoyle--Lyttleton (BHL) rate at the measured density (blue) and at an unknown position in the local ISM (grey; phases drawn by their volume filling fractions, \citealt{2001RvMP...73.1031F}; Appendix~\ref{app:supply}): the 95\% range shrinks from 6.7 to 1.8 dex.}
\label{fig:fuel}
\end{figure*}

\section{The gas supply of Gaia BH27}\label{sec:fuel}

\subsection{Density and speed}

In the dust map of \citet{2024A&A...685A..82E}, Gaia BH27 lies between a dust wall at 90~pc and a cloud at 220~pc (Figure~\ref{fig:fuel}a). The gas at its position has $n_{\rm H}=0.13$~cm$^{-3}$, with a 95\% range of 0.03--0.23~cm$^{-3}$, and is warm and partly ionised, like the clouds around the Sun. Neighbouring sight lines, the reddening of the white dwarf and the HI4PI survey \citep{2016A&A...594A.116H} give the same density (Appendix~\ref{app:density}).

The black hole moves through this gas at $v=42$ (24--88)~km~s$^{-1}$, about five times the sound speed. Most of the uncertainty comes from the systemic radial velocity, which is measured from the broad lines of the white dwarf \citep{2026arXiv261205617E}. Gas that passes within the accretion radius $R_{\rm a}=2GM/v^2\approx8$~AU is bound to the black hole. Without a magnetic field, it is captured at the Bondi--Hoyle--Lyttleton (BHL) rate \citep{1939PCPS...35..405H,1952MNRAS.112..195B,2004NewAR..48..843E},
\begin{equation}
\dot M_{\rm BHL}=\frac{4\pi G^2M^2\rho}{(v^2+c_s^2)^{3/2}}=5.8\times10^{10}~{\rm g~s^{-1}},
\end{equation}
where $\rho$ is the gas density and $c_s$ the sound speed. The 95\% range is $(0.5$--$35)\times10^{10}$~g~s$^{-1}$, and the median is $5\times10^{-9}$ of the Eddington rate $\dot M_{\rm Edd}=10L_{\rm Edd}/c^2$. This range spans less than two orders of magnitude. For a black hole at an unknown position in the ISM it would span almost seven (Figure~\ref{fig:fuel}b).

\subsection{Magnetic field}

Dust polarisation \citep{2020A&A...641A...4P}, pulsar rotation measures \citep{2005AJ....129.1993M} and the IBEX measurement of the cloud around the Sun \citep{2016ApJ...818L..18Z} give a field of $2.9~\mu$G at the black hole. The ratio of gas to magnetic pressure is $\beta=0.44$ (0.07--1.9), and the field lies about $60^\circ$ from the direction of motion (Appendices~\ref{app:beta} and~\ref{app:psr}). A field of this strength affects the capture, and we use its strength and direction together with the Mach number as input for the simulations.

\subsection{Rotation}\label{sec:rotation}

The white dwarf orbits at 14~AU, outside the capture region. It changes the capture rate by only about 10\% on average, but its gravity pulls the gas on one side of the black hole more strongly than on the other, and the captured gas acquires angular momentum about the black hole. The gas starts to circle the black hole at about $10^6$ Schwarzschild radii ($R_{\rm s}$), at one fiftieth of $R_{\rm a}$ (Appendix~\ref{app:velocity}). Inside this radius it moves inwards only as turbulent stresses remove its angular momentum. Because the gas is captured much farther out, rotation affects mainly the density near the horizon, and with it the emission (Section~\ref{sec:signal}).

\begin{figure*}
\centering
\includegraphics[width=\textwidth]{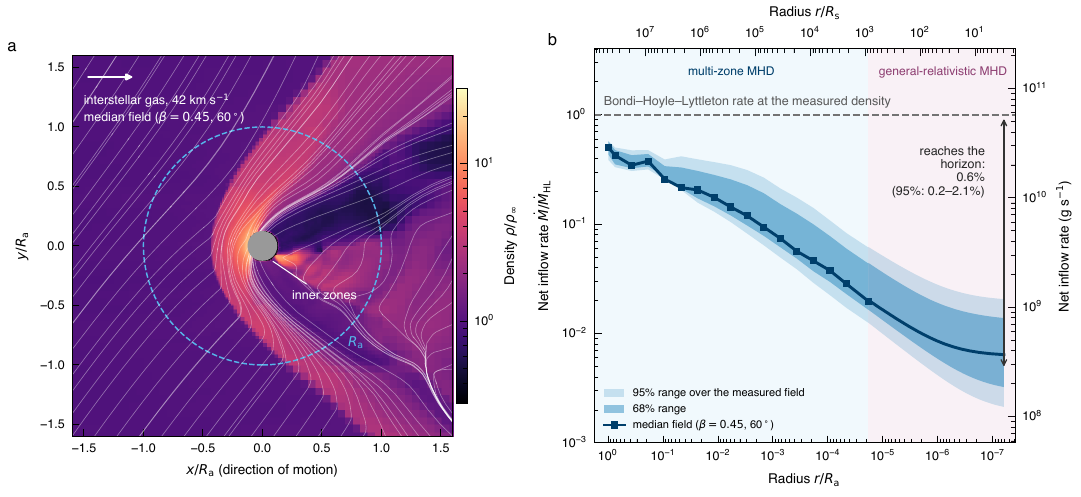}
\caption{Inflow from the interstellar medium to the horizon. (a) Multi-zone simulation at the Mach number of Gaia BH27: density in the plane of the motion and the field for the median field, $\beta=0.45$ at $60^\circ$; white: field lines; dashed: accretion radius; grey disc: region evolved by the inner zones. (b) Net inflow rate through spheres of radius $r$, in units of $\dot M_{\rm HL}=\pi R_{\rm a}^2\rho v$ (left) and in g~s$^{-1}$ at the measured density (right). Blue background: radii followed by the multi-zone simulations; line: the run at the measured field (median value $\beta=0.45$ at $60^\circ$). Pink background: radii followed by the general-relativistic simulations. Bands: 68\% and 95\% ranges over the uncertainty of the field (Appendices~\ref{app:mz} and~\ref{app:gr}). Arrow: horizon rate midway between the two limits of the mapping. Dashed horizontal: BHL rate.}
\label{fig:horizon}
\end{figure*}

\section{From capture to the horizon}\label{sec:horizon}

The gas falls from $R_{\rm a}$ to the horizon through more than seven orders of magnitude in radius. We used two sets of simulations. Multi-zone magnetohydrodynamic (MHD) simulations \citep{2023ApJ...959L..22C,2024ApJ...977..200C,2025ApJ...987..202G} with AthenaK \citep{2026ApJS..283...27S} cover the flow from outside the capture region to $880R_{\rm s}$ (Appendix~\ref{app:mz}), and general-relativistic MHD simulations cover it from there to the horizon (Appendix~\ref{app:gr}). Figure~\ref{fig:horizon}b shows the inflow rate over the whole range.

\subsection{Capture}

Without a magnetic field, the gas passes through a bow shock, converges on the axis behind the black hole and falls back onto it \citep{2004NewAR..48..843E}. With a field, the field lines drape around the black hole and are stretched into the wake (Figure~\ref{fig:horizon}a), where their tension and pressure keep gas away from the axis. At the measured field the capture rate is reduced to 0.26 of the BHL rate, or $1.5\times10^{10}$~g~s$^{-1}$. This value depends little on the strength of the interstellar field, because compression amplifies the field until its pressure is comparable to that of the gas (Appendix~\ref{app:sz}).

Three quarters of the hydrogen is neutral and does not feel the field directly. The atoms travel tens of $R_{\rm a}$ between collisions. Even so, collisions in the wake and charge exchange with the ions bind enough of them to the black hole that the total capture rate, 0.22 of the BHL rate (0.10--0.69), is close to that of a single fluid (Appendix~\ref{app:neutral}).

\subsection{Inflow and outflow}

Most of the captured gas turns back before it reaches the horizon. Inside the capture region the net inflow rate decreases as $\dot M\propto r^{s}$ with $s=0.35$, and at $880R_{\rm s}$ it is 2\% of the BHL rate. Inside about $50R_{\rm s}$ no more gas flows out and the rate is constant. At the measured field 0.6\% of the BHL rate reaches the horizon, or $3.7\times10^8$~g~s$^{-1}$. The range is 0.2--2.1\% for the uncertainties of the field and of the scaling between the two sets of simulations (Figure~\ref{fig:horizon}b), and 0.1--2.9\% if the capture of neutral gas is included.

Near the horizon the magnetic pressure is comparable to the gas pressure. The magnetic flux through the horizon stays below half of the value at which it would arrest the inflow \citep{2003PASJ...55L..69N,2011MNRAS.418L..79T} in all but one of the runs (Appendix~\ref{app:gr}).

\section{The emission of Gaia BH27}\label{sec:signal}

\subsection{A hot, rotating flow}

At this low rate the gas does not have time to cool, and it forms a hot, radiatively inefficient flow \citep{1995ApJ...452..710N} like the one onto Sagittarius~A$^*$ \citep{2022ApJ...930L..16E}. Electrons with temperatures of $10^{10}$--$10^{11}$~K emit synchrotron radiation from radio to infrared frequencies.

We computed the emission from the inflow rate, the magnetic field, the electron temperature and the density of the flow (Appendix~\ref{app:flow}). The inflow rate and the field come from our simulations. The electron temperature follows from the energy equation of the electrons, with their share of the heat taken from kinetic simulations of plasma turbulence \citep{2019PNAS..116..771K}. The density depends on the inflow speed. The gas of Gaia BH27 rotates (Section~\ref{sec:rotation}), and its inflow speed is set by turbulent viscosity. At $10R_{\rm s}$ it is about 1\% of the speed of light, thirty times slower than free fall, and the density is higher than in free fall by the same factor. We assume that rotation does not change the inflow rate, because multi-zone simulations of magnetised gas show that rotation of the supplied gas plays little role in it \citep{2024ApJ...977..200C}. In viscous flows without strong fields rotating gas loses more mass, and the emission would be fainter (Appendix~\ref{app:rotdep}).

\begin{figure*}
\centering
\includegraphics[width=\textwidth]{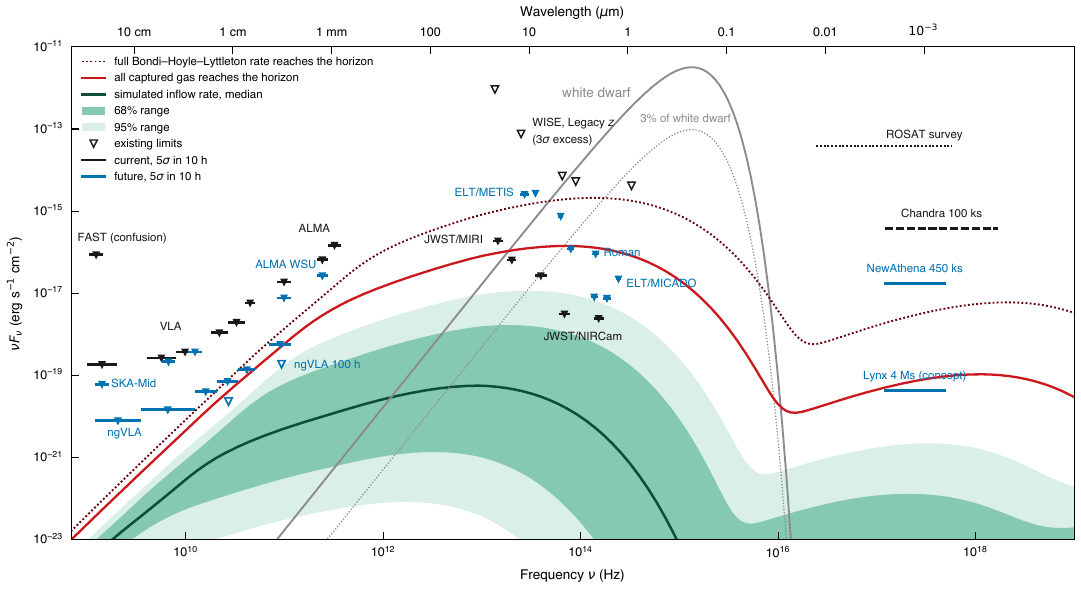}
\caption{Predicted spectra of Gaia BH27 and sensitivities of telescopes. Green line: simulated inflow rate at the measured field and median supply; green bands: 68\% and 95\% ranges. Red: the same flow if all captured gas reached the horizon; dotted: if the full BHL supply reached it. Grey: white dwarf photosphere and 3\% of it. Open black triangles: $3\sigma$ limits on excess emission (Legacy Surveys $z$, WISE); dotted bar: ROSAT. Bars: $5\sigma$ point-source limits in 10~h for operating (black) and planned (blue) facilities; open blue triangles: the ngVLA in 100~h; FAST at its confusion limit (Appendix~\ref{app:sens}).}
\label{fig:spectrum}
\end{figure*}

\subsection{Predicted flux}

\begin{table}
\caption{Predicted signal of Gaia BH27.}
\label{tab:signal}
\centering
\small
\begin{tabular*}{\hsize}{@{\extracolsep{\fill}}lcc@{}}
\toprule
 & Median & 95\% range \\
\midrule
\grouprow{3}{Simulated inflow rate} \\
\addlinespace[2pt]
Luminosity (erg~s$^{-1}$) & $5\times10^{23}$ & $8\times10^{20}$--$9\times10^{25}$ \\
Flux at 27~GHz (nJy) & 5.2 & 0.04--44 \\
Flux at 93~GHz (nJy) & 5.1 & 0.03--170 \\
\addlinespace[2pt]
Detection in 100~h & \multicolumn{2}{c}{$P=0.008$} \\
\quad if $v<33$~km~s$^{-1}$ & \multicolumn{2}{c}{$P=0.04$\phantom{0}} \\
Detection in 1000~h & \multicolumn{2}{c}{$P=0.10$\phantom{0}} \\
\midrule
\grouprow{3}{All captured gas reaches the horizon} \\
\addlinespace[2pt]
Flux at 27~GHz (nJy) & 150 & 29--360 \\
\addlinespace[2pt]
Detection in 10~h & \multicolumn{2}{c}{$P=0.42$\phantom{0}} \\
Detection in 100~h & \multicolumn{2}{c}{$P=0.85$\phantom{0}} \\
\bottomrule
\end{tabular*}
\tablefoot{The probabilities $P$ of a $5\sigma$ detection by ngVLA (Appendix~\ref{app:limits}).}
\end{table}

Figure~\ref{fig:spectrum} shows the predicted spectrum and Table~\ref{tab:signal} lists the main values. The emission peaks in the infrared, but there the white dwarf is much brighter. In the radio the white dwarf is dark, and the ngVLA will be the most sensitive telescope. The predicted flux at 27~GHz is 5~nJy, 16 times below the $5\sigma$ limit of 85~nJy in 100~h.

The flux has a 95\% range of 0.04--44~nJy, whose upper end is within a factor of two of the limit. The probability of a detection in 100~h is about 1\%. It is 4\% if the speed is close to its minimum of 31~km~s$^{-1}$, because the capture rate scales as $v^{-3}$.

If all of the captured gas reached the horizon, the ngVLA would detect the flow in 100~h with a probability of 0.85. A non-detection would support the loss of gas between capture and horizon that we find in the simulations. If the full BHL rate reached the horizon, the flow would exceed the archival infrared limits \citep{2019AJ....157..168D,2014AJ....147..108L} in a third of the cases. We discuss infrared and X-ray observations in Section~\ref{sec:irx}.

\begin{figure*}
\centering
\includegraphics[width=\textwidth]{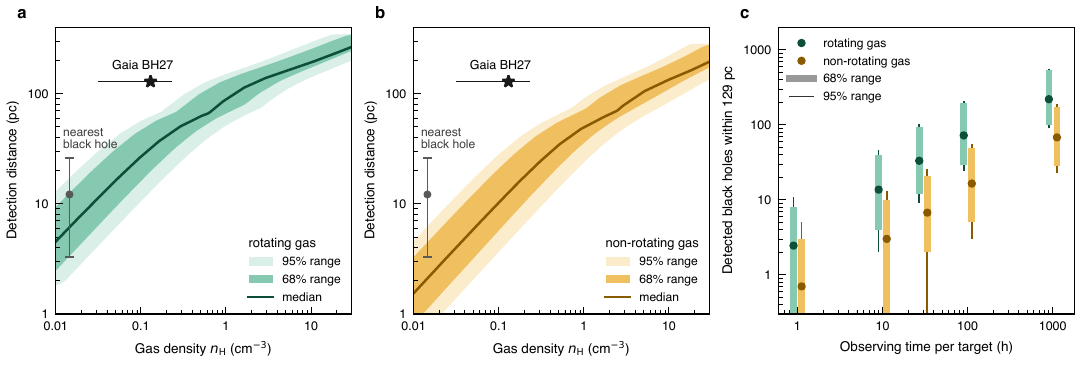}
\caption{Black holes detectable with the ngVLA. (a) Distance to which the flow of a black hole with the mass and speed of Gaia BH27 is detected at $5\sigma$ in 100~h, against the density of the gas around it, if the gas rotates because of a companion. Bands: ranges over field, capture of the neutral gas and mapping. Star: Gaia BH27 with the 95\% range of its gas density. Grey point: distance of the nearest black hole, median and 95\% range. (b) The same if the gas does not rotate. (c) Number of detectable black holes within 129~pc against the observing time per target. The ranges include the uncertainty of the local density of black holes and the Poisson scatter.}
\label{fig:detection}
\end{figure*}

\section{Black holes nearer than Gaia BH27}\label{sec:near}

The ngVLA would detect Gaia BH27 if it were four times nearer or in gas about twenty times denser. In this section we estimate how many black holes in the solar neighbourhood meet these conditions.

\subsection{Number of nearby black holes}

We distributed the $10^8$ black holes of the Galaxy \citep{2002MNRAS.334..553A} in an exponential disc with a scale length of 2.6~kpc and the Sun at 8.2~kpc. The scale height is uncertain, because natal kicks thicken the disc of black holes. For values between 0.3~kpc, as for the disc stars, and 1~kpc we obtain a local density of $(0.5$--$1.7)\times10^{-4}$~pc$^{-3}$. About 830 (410--1590) black holes then lie within 129~pc and 3 (0--11) within 20~pc. The nearest is at 12 (3--26)~pc.

Many of these black holes move through gas like that around Gaia BH27. In the dust map of \citet{2020A&A...639A.138L}, which covers the whole volume around the Sun, the median density within 129~pc is 0.12~cm$^{-3}$, and clouds with more than 1~cm$^{-3}$ fill 7\% of the volume.

\subsection{Detection distance}

The flux of a black hole at a given distance increases with the density of the gas, because at a higher inflow rate the flow contains more electrons and a stronger field. It also depends on whether the gas rotates. The gas of Gaia BH27 rotates because of the white dwarf. Most black holes have no companion, and their gas rotates only if the density or velocity of the ISM varies across the capture region. We computed the flux for rotating gas, as at Gaia BH27, and for gas that arrives without rotation, as in our simulations, with its density, speed and temperature taken directly from them. Non-rotating gas falls in several times faster, is less dense and is about six times fainter at 27~GHz.

Figures~\ref{fig:detection}a and~b and Table~\ref{tab:near} show the distance out to which the ngVLA detects a black hole with the mass and speed of Gaia BH27 in 100~h at the simulated inflow rate. In gas of the same density it is 32~pc (13--62~pc) with rotation and 13~pc (5--33~pc) without. In gas with $n_{\rm H}=1$~cm$^{-3}$ the flux is 8 times higher with rotation and 15 times higher without, and the distance grows to 89~pc (51--151~pc) and 49~pc (24--91~pc). The field of view of the ngVLA is too small to search the sky at this depth, so the positions have to come from other surveys.

\begin{table*}
\caption{Black holes detectable with the ngVLA.}
\label{tab:near}
\centering
\small
\begin{tabular*}{\textwidth}{@{\extracolsep{\fill}}rcccccccc@{}}
\toprule
 & \multicolumn{4}{c}{Rotating gas} & \multicolumn{4}{c}{Non-rotating gas} \\
\cmidrule(lr){2-5}\cmidrule(l){6-9}
Time & $d(0.13)$ & $d(1)$ & $N_{20}$ & $N_{129}$ & $d(0.13)$ & $d(1)$ & $N_{20}$ & $N_{129}$ \\
(h) & (pc) & (pc) & & & (pc) & (pc) & & \\
\midrule
10 & 18 (7--35) & 50 (29--85) & 2.8 (0--10) & 14 (2--46) & 7 (3--19) & 28 (13--51) & 1.6 (0--8) & 3 (0--13) \\
100 & 32 (13--62) & 89 (51--151) & 3.0 (0--11) & 72 (24--211) & 13 (5--33) & 49 (24--91) & 2.4 (0--10) & 17 (3--56) \\
1000 & 57 (23--110) & 157 (91--268) & 3.1 (0--11) & 220 (90--559) & 23 (8--59) & 88 (42--161) & 2.9 (0--11) & 68 (23--187) \\
\bottomrule
\end{tabular*}
\tablefoot{Time: observing time per target. $d(0.13)$, $d(1)$: distance at which the flow is detected at $5\sigma$ at 27 or 93~GHz for
$n_{\rm H}=0.13$ and 1~cm$^{-3}$. $N_{20}$, $N_{129}$: number of black holes detected within 20 and 129~pc, out of 3.1 (0--11) and 830 (410--1590). In brackets: 95\% ranges, as in
Figure~\ref{fig:detection}.}
\end{table*}

\subsection{Number of detections}

To count the detectable black holes, we placed them uniformly within 129~pc and fed each from the gas at its position in the dust map, with the speed, mass and field of Gaia BH27 (Figure~\ref{fig:detection}c, Table~\ref{tab:near}). With 100~h per target the ngVLA detects 72 (24--211) black holes if their gas rotates and 17 (3--56) if it does not. Within 20~pc, 99\% of the black holes are detected with rotation and 79\% without. Farther out the detected black holes are mostly in clouds, and half of all detections are at more than about 90~pc.

The dust map is most reliable in clouds, and black holes in gas denser than 1~cm$^{-3}$ alone give 38 (11--104) detections with rotation and 11 (1--38) without in 100~h. The numbers change by a factor of about two if the black holes are slower or faster than Gaia BH27 (Appendix~\ref{app:limits}).

\section{Discussion}\label{sec:discussion}

\subsection{Measuring the accreted fraction}

An ngVLA detection would measure the accretion efficiency of an isolated stellar-mass black hole. The flux depends on the density of the gas, the speed of the black hole and the fraction of the gas that reaches the horizon. Within a few hundred parsecs, dust maps constrain the density and astrometry constrains most of the speed, so a measured flux connects the gas measured on parsec scales to the fraction that reaches the horizon. At the distance of Gaia BH27, the ngVLA would have an even chance of a detection in 100~h if 8\% of the BHL rate reached the horizon. For a black hole at 12~pc in the same gas, the 0.6\% of our simulations is enough.

Existing measurements of this fraction come from supermassive black holes fed by hot gas, such as Sagittarius~A$^*$ and M87 \citep{2013Sci...341..981W,2015MNRAS.451..588R}. A detection of a black hole accreting interstellar gas would extend this test to masses about one million times lower and show whether the strong mass loss between capture and horizon found in supermassive systems also operates in isolated stellar-mass black holes.

\subsection{Rotation of the gas and spin of the black hole}

At the same inflow rate, rotating gas is about six times brighter in the radio than non-rotating gas. At Gaia BH27 the white dwarf causes the rotation. For black holes without a companion, the rotation depends on the structure of the ISM on scales of a few astronomical units, which dust maps do not resolve.

Our simulations assume a black hole without spin. A spinning black hole can launch a jet from the gas that it captures \citep{2023ApJ...950...31K}. For the magnetic flux in our simulations, a fast jet would be fainter at 27~GHz than the flow (Appendix~\ref{app:limits}).

\subsection{The white dwarf, the infrared and X-rays}\label{sec:irx}

The white dwarf has no wind and adds no gas to the flow. In the radio it does not disturb the observation. At 27~GHz its photosphere is thousands of times fainter than the flow, and baselines longer than about 25~km resolve the pair, which has a separation of $0.1''$.

The flow emits most of its power in the infrared, but the James Webb Space Telescope (JWST) cannot detect it. The white dwarf, with a temperature of 16\,000~K \citep{2026arXiv261205617E}, is $10^7$ times brighter than the flow at 2~$\mu$m, $3\times10^5$ times at 4.4~$\mu$m and 3000 times at 15~$\mu$m. The resolution of JWST is $0.07''$ at 2~$\mu$m, $0.14''$ at 4.4~$\mu$m and $0.5''$ at 15~$\mu$m. At 15~$\mu$m, where the contrast is lowest, JWST does not resolve the pair, and the flow would add less than 0.1\% to a photosphere that is known to a few per cent. The flow is also too faint by itself. Its infrared emission comes from the hottest electrons, within a few $R_{\rm s}$ of the horizon, and decreases steeply with the inflow rate. Without the white dwarf, the median flux at 4.4~$\mu$m would still be 180 times below the 10-h limit of JWST, and only the upper end of the 95\% range exceeds this limit (Figure~\ref{fig:spectrum}). The Extremely Large Telescope will resolve the pair, but its limits are also far above the median flux.

In X-rays the white dwarf is dark, and the sensitivity of the telescopes is the only limitation. The density of the flow is so low that the hot electrons emit very little bremsstrahlung and scatter few photons to X-ray energies. The thermal X-ray luminosity is $5\times10^{18}$~erg~s$^{-1}$, and $10^{22}$~erg~s$^{-1}$ at the upper end of the 95\% range. A 100-ks Chandra observation reaches $2\times10^{27}$~erg~s$^{-1}$. If part of the electrons is accelerated, the flow is brighter but still more than 50 times below this limit (Appendix~\ref{app:limits}).

For a black hole without a companion the infrared is not affected by a bright neighbour. JWST would detect a flow like that of Gaia BH27 out to 10~pc in 10~h, and the ngVLA out to 18~pc in the same time. For the nearest black holes, observations with both telescopes would measure the spectrum on both sides of its peak.

\section{Conclusions}\label{sec:conclusions}

We followed the interstellar gas around Gaia BH27 from the capture region to the event horizon. The dust map and the astrometric orbit give a warm-gas density of $n_{\rm H}=0.13$~cm$^{-3}$ (95\% range $0.03$--$0.23$) and a BHL supply of $5.8\times10^{10}$~g~s$^{-1}$ (95\% range $(0.5$--$35)\times10^{10}$~g~s$^{-1}$). In the MHD simulations the magnetic field reduces the capture rate to $0.26$ of the BHL rate. Most of the captured gas flows back out, and the general-relativistic simulations give a horizon rate of $0.6\%$ of the BHL rate, with a 95\% range of $0.1$--$2.9\%$.

This low horizon rate makes Gaia BH27 faint. Its radio flux is 16 times below the limit of a 100-h ngVLA observation, while the white dwarf hides the already faint infrared flow and the X-ray luminosity remains far below present limits. We applied the same model to isolated black holes in the solar neighbourhood. A 100-h ngVLA observation reaches 32~pc (13--62~pc) for rotating gas and 13~pc (5--33~pc) for non-rotating gas. If the positions are known, the local population contains 72 (24--211) detectable black holes for rotating gas and 17 (3--56) for non-rotating gas within 129~pc, the distance of Gaia BH27.

Gaia astrometry, microlensing and dust maps can identify nearby black hole candidates and determine the gas supply before a radio observation. The ngVLA can then measure how much of that supply reaches the horizon, testing whether the strong mass loss found here is a general property of isolated stellar-mass black holes. JWST could also detect isolated black holes without a bright companion in the infrared, especially if they lie in dense nearby clouds.

\section*{Data availability}
The observational data are public: the three-dimensional dust maps \citep{2024A&A...685A..82E,2020A&A...639A.138L}, the ROSAT all-sky survey, the Legacy Surveys DR10, unWISE and VLASS. The simulations were performed with AthenaK and Athena++.

\section*{Acknowledgements}
Y. W. thanks Di Fan for long-standing support. The author used Claude (Anthropic) to help edit the text and to write code. The author checked and takes full responsibility for the content.

\newpage
\appendix
\section{Supply of Gaia BH27}\label{app:supply}
\subsection{System parameters}\label{app:params}
We adopt the distance, mass and orbit of Gaia BH27 from our joint fit of the Gaia astrometry, archival ground-based astrometry and white-dwarf rotation timing, which agrees with \citet{2026arXiv261205617E}: $d=128.7$~pc, $M_{\rm BH}=8.75\pm0.26\,M_\odot$, white-dwarf mass $1.1\,M_\odot$, semi-major axis 13.8~AU and eccentricity 0.14. A fit of magnetic models to the DESI spectrum of the white dwarf, corrected for its gravitational redshift and orbital motion, gives the systemic radial velocity $\gamma=-24\pm35$~km~s$^{-1}$ \citep{2026arXiv261205617E}. We propagate this posterior directly into the relative-speed and supply distributions.

\subsection{Gas density at the black hole}\label{app:density}
We read the three-dimensional dust map of \citet{2024A&A...685A..82E} along the sight line to Gaia BH27 and along eight neighbouring HEALPix pixels (nside 256). The extinction density at the distance of the black hole, averaged over $\pm2\sigma$ of the distance posterior, was converted to $A_V$ with $A_V=2.8E$ (\citealt{2023MNRAS.524.1855Z}) and to hydrogen column with $N_{\rm H}/A_V=2.21\times10^{21}$~cm$^{-2}$~mag$^{-1}$ (\citealt{2009MNRAS.400.2050G}). This gives $n_{\rm H}=0.13\pm0.05$~cm$^{-3}$, with the uncertainty including the map posterior and the scatter between neighbouring sight lines (0.12--0.17~cm$^{-3}$). The same map gives a colour excess $E(B-V)=0.010$ to the white dwarf, the value adopted in the fit of the white-dwarf spectrum, so the dust and gas estimates are consistent. The map resolves the parsec-scale structure that sets the local mean supply. We use its posterior and the neighbouring sight lines as the direct constraint on the gas around the system; smaller-scale fluctuations are a possible additional source of scatter.

The white dwarf does not change this density. The map measures the gas now at the position of the system, whatever its origin, so material shed in the binary's past and still within a few parsecs is already included. Closer in, the gas within $R_{\rm a}$ is replaced by upstream gas every $R_{\rm a}/v\approx1$~yr, and the white dwarf adds none: it has no wind, and its magnetosphere ends well inside the orbit (Appendix~\ref{app:psr}).

Independent HI4PI columns and Na~I absorption toward nearby stars give the same column-density trend, supporting the dust-to-gas conversion and the local density estimate.

\subsection{Relative velocity and capture rate}\label{app:velocity}
We drew $2\times10^5$ samples from the orbit posterior and the systemic-velocity posterior, transformed them to Galactic velocities relative to the local standard of rest \citep{2010MNRAS.403.1829S}, and included the observed bulk-velocity dispersion of nearby clouds. The heliocentric transverse speed is $31.6\pm0.3$~km~s$^{-1}$ and the relative speed is $v=42$ (24--88)~km~s$^{-1}$. The HI velocity toward Gaia BH27 is consistent with gas at rest, while the broader cloud-velocity distribution supplies the high-speed tail. With $c_s=9$~km~s$^{-1}$, the Bondi--Hoyle--Lyttleton rate
$\dot M_{\rm BHL}=4\pi G^2M^2\mu m_p n_{\rm H}/(v^2+c_s^2)^{3/2}$ with $\mu=1.4$ is $5.8\times10^{10}$ (0.5--35)$\times10^{10}$~g~s$^{-1}$. We use $\dot M_{\rm Edd}=10L_{\rm Edd}/c^2$.

The white dwarf deflects the gas before capture, and the black hole moves about the centre of mass at 2.8~km~s$^{-1}$. Ballistic orbits in the binary potential give $j=0.09R_{\rm a}v$ (0.04--0.20 over the orbit), corresponding to $r_{\rm circ}\approx9\times10^5R_{\rm s}$. The white dwarf changes the mean capture rate by only 8\%, well below the BHL-supply uncertainty. We therefore use the binary calculation to set the circularisation scale and the MHD simulations to determine the capture and inward flow.

\subsection{Capture of the neutral gas}\label{app:neutral}
Warm clouds around the Sun contain both ions and neutrals \citep{2008A&A...491...53S}. We followed neutral atoms through elastic collisions, charge exchange and ionisation, using the measured temperature and the collision cross-sections appropriate to the local warm phase \citep{2005JGRA..11012213L,1997ADNDT..65....1V}. The neutral capture rate spans 0.38--1.1 in units of the neutral ballistic rate, with the lower range 0.06--0.09 when only orbits remaining inside $R_{\rm a}$ are counted.

We combine the neutral rate with the ionised component and propagate the resulting supply range through the MHD capture and GR inner-flow models. The total capture rate is 0.22 of the BHL rate (0.10--0.69). A single-fluid treatment gives 0.29 (0.26--0.39), so we use the single-fluid value for the central result and the two-component supply for flux ranges and detection probabilities.

\subsection{Supply at an unknown position}\label{app:unknown}
For Figure~\ref{fig:fuel}b we drew $4\times10^5$ samples of the relative speed and, at the measured density, of $n_{\rm H}$ as in Appendix~\ref{app:velocity}, with $c_s=9$~km~s$^{-1}$. At an unknown position, the phase is drawn with the volume filling fractions of \citet{2001RvMP...73.1031F} (hot ionised 0.50, warm ionised 0.35, warm neutral 0.15, cold neutral 0.03, molecular 0.005, renormalised), and the density and temperature are drawn log-uniformly within the ranges listed there for that phase; the sound speed follows from the temperature and the mean particle mass of the phase. The 95\% range of $\log_{10}\dot M_{\rm BHL}$ is 1.8~dex at the measured density and 6.7~dex at an unknown position, $5\times10^{9}$--$3.5\times10^{11}$ and $2\times10^{6}$--$9\times10^{12}$~g~s$^{-1}$.

\section{Magnetic field, plasma beta and the capture rate}\label{app:beta}
We estimated the field at Gaia BH27 from dust polarisation, pulsar rotation measures and the IBEX ribbon. The three tracers agree on a field of $|B|=2.9$ (1.7--5.2)~$\mu$G, with the line-of-sight and plane-of-sky components fixing the field inclination. Combining the field, density, temperature and ionisation-fraction posteriors gives $\beta=0.44$ with a 95\% range of 0.07--1.9. The run at the measured field, $\beta=0.45$ and $60^\circ$ to the motion, gives $\dot M/\dot M_{\rm HL}=0.26$ at $0.094R_{\rm a}$.

For the field uncertainty we draw the measured angle distribution and interpolate the fourteen-zone rates in $\log\beta$ and angle. The resulting capture rate is 0.29 (0.26--0.39) of $\dot M_{\rm HL}$. The simulations show that the capture varies smoothly across the measured field range, with the smallest rate near a $60^\circ$ field. At Mach 4.7, $\dot M_{\rm HL}$ differs from $\dot M_{\rm BHL}$ by only 7\%, so the simulated ratio can be applied directly to the BHL supply. The measured-field capture rate is $1.5\times10^{10}$~g~s$^{-1}$, or $\dot m=1.2\times10^{-9}$.

\section{Field orientation, pulsar rotation measures and the white dwarf's magnetosphere}\label{app:psr}
The Planck dust maps and nearby stars give a field position angle about $55$--$61^\circ$ from the transverse motion. Pulsar rotation measures in the surrounding region give a coherent line-of-sight field of $1.8\pm0.7~\mu$G. Combining these components with the systemic-velocity posterior gives a three-dimensional field angle with median $63^\circ$, a 95\% range of $27$--$89^\circ$, and a probability of only 0.04 for an angle below $30^\circ$.

The white dwarf's magnetosphere remains well inside its 13.8-AU orbit for the measured surface-field range, and its spin-down wind pressure is below the ram pressure of the interstellar gas. It therefore sets the captured gas's angular-momentum scale without supplying a wind or changing the upstream density.

\section{Multi-zone simulations}\label{app:mz}
\begin{figure*}
\centering
\includegraphics[width=\textwidth]{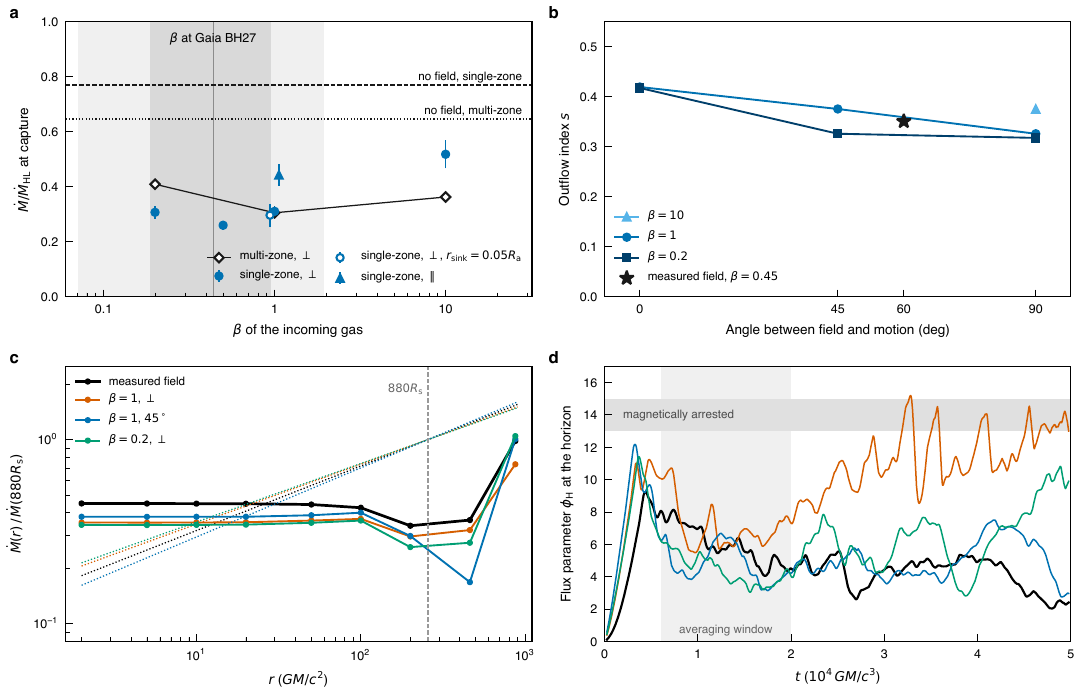}
\caption{Simulations behind Figure~\ref{fig:horizon}. (a) Net inflow rate at the capture against the upstream $\beta$, in units of $\dot M_{\rm HL}=\pi R_{\rm a}^2\rho v$: single-zone runs through twice the absorbing radius (error bars: standard deviation in time) and multi-zone runs through $0.094R_{\rm a}$. Grey: median, 68\% and 95\% ranges of $\beta$ at Gaia BH27. (b) Outflow index $s$ of $\dot M\propto r^{s}$ inside $0.01R_{\rm a}$ in the fourteen-zone simulations, against the angle between the upstream field and the motion. (c) General-relativistic runs: net inflow rate through spheres of radius $r$, averaged over $t=6000$--$2\times10^4\,GM/c^3$, in units of the multi-zone rate at $r_{\rm b}$, where $880R_{\rm s}$ is placed; dotted: the multi-zone power law of each run. (d) Magnetic flux parameter at the horizon in the same runs (running mean over $500\,GM/c^3$); grey band: magnetically arrested flows.}
\label{fig:sims}
\end{figure*}

We solved ideal magnetohydrodynamics with the GPU code AthenaK \citep{2026ApJS..283...27S}. A uniform Mach-4.7 wind enters a $[-6,6]^3R_{\rm a}$ box, with an absorbing inner boundary and outflow conditions elsewhere. The upstream field is uniform and is set perpendicular, oblique or parallel to the motion. We use code units with $R_{\rm a}=1$ and $\dot M_{\rm HL}=\pi$. The Alfv\'en-speed ceiling and the mass it adds are monitored in every run.

We followed the gas inward with the cyclic-zoom multi-zone method of AthenaK \citep{2025ApJ...987..202G}, which evolves nested zones successively \citep{2023ApJ...959L..22C,2024ApJ...977..200C}. The adopted hierarchy has fourteen zones and reaches $r_{\rm sink}=1.2\times10^{-5}R_{\rm a}$, with the innermost rate sphere at $880R_{\rm s}$. Eight- and ten-zone calculations provide depth tests. The adopted runs use $v_{\rm A,max}=4v_{\rm ff}$, with lower ceilings used only in dedicated tests.

We measure net inflow on spherical shells and average over the settled part of each visit and over $t\ge8R_{\rm a}/v$. The quoted errors are the scatter between visits. The outflow index is fitted to the profile inside $0.01R_{\rm a}$. Every fourteen-zone profile follows this power law to within 5--12\% down to $880R_{\rm s}$.

\begin{table*}
\caption{Multi-zone simulations.}
\label{tab:mz}
\centering
\small
\begin{tabular*}{\textwidth}{@{\extracolsep{\fill}}lcccccr@{\extracolsep{0pt}\,$\pm$\,}l@{\extracolsep{\fill}}ccc@{}}
\toprule
$\beta$ & Field & Zones & $v_{\rm A,max}$ & $t_{\rm end}$ & $\dot M(0.094R_{\rm a})$ & \multicolumn{2}{c}{$\dot M(1.5r_{\rm sink})$} & $s$ & $\phi$ & Ceiling \\
 & & & ($v_{\rm ff}$) & ($R_{\rm a}/v$) & ($\dot M_{\rm HL}$) & \multicolumn{2}{c}{($\dot M_{\rm HL}$)} & & & (\%) \\
\midrule
\grouprow{11}{Adopted runs} \\
\addlinespace[2pt]
$\infty$ & -- & 8 & -- & 30 & 0.65 & 0.25 & 0.06 & 0.31 & -- & -- \\
10  & $\perp$ & 14 & 4 & 40 & 0.36 & 0.014 & 0.003 & 0.38 & 4.2 & $<0.01$ \\
1   & $\perp$ & 14 & 4 & 40 & 0.31 & 0.023 & 0.007 & 0.33 & 4.1 & $<0.01$ \\
1   & $45^\circ$ & 14 & 4 & 40 & 0.28 & 0.013 & 0.003 & 0.38 & 4.2 & $<0.01$ \\
1   & $\parallel$ & 14 & 4 & 40 & 0.34 & 0.0081 & 0.0018 & 0.42 & 4.1 & $<0.01$ \\
0.45 & $60^\circ$ & 14 & 4 & 40 & 0.26 & 0.020 & 0.004 & 0.35 & 4.3 & 0.01 \\
0.2 & $\perp$ & 14 & 4 & 40 & 0.41 & 0.067 & 0.019 & 0.32 & 4.1 & 0.04 \\
0.2 & $45^\circ$ & 14 & 4 & 40 & 0.27 & 0.024 & 0.006 & 0.33 & 4.2 & 0.01 \\
0.2 & $\parallel$ & 14 & 4 & 40 & 0.17 & 0.0052 & 0.0011 & 0.42 & 4.3 & 21 \\
\midrule
\grouprow{11}{Tests of the depth, the visit length and the ceiling} \\
\addlinespace[2pt]
10  & $\perp$ & 8 & 2 & 60 & 0.33 & 0.095 & 0.026 & 0.32 & 4.2 & 0.6 \\
1   & $\perp$ & 8 & 4 & 40 & 0.30 & 0.082 & 0.024 & 0.39 & 4.6 & $<0.01$ \\
1   & $45^\circ$ & 8 & 4 & 40 & 0.28 & 0.062 & 0.013 & 0.40 & 4.4 & $<0.01$ \\
1   & $\parallel$ & 8 & 4 & 40 & 0.35 & 0.042 & 0.009 & 0.46 & 4.7 & $<0.01$ \\
0.2 & $\perp$ & 8 & 4 & 60 & 0.41 & 0.24 & 0.07 & 0.28 & 4.3 & 0.01 \\
0.2 & $45^\circ$ & 8 & 4 & 40 & 0.27 & 0.088 & 0.022 & 0.40 & 4.8 & $<0.01$ \\
0.2 & $\parallel$ & 8 & 4 & 40 & 0.17 & 0.027 & 0.004 & 0.46 & 4.7 & 2.8 \\
$\infty^{a}$ & -- & 8 & -- & 30 & 0.65 & 0.21 & 0.14 & 0.33 & -- & -- \\
1   & $\perp$ & 8 & 8 & 32 & 0.34 & 0.087 & 0.026 & 0.35 & 4.1 & $<0.01$ \\
0.2 & $\parallel$ & 8 & 8 & 34 & 0.17 & 0.024 & 0.004 & 0.49 & 4.8 & $<0.01$ \\
1   & $\perp$ & 8 & 2 & 60 & 0.31 & 0.147 & 0.039 & 0.28 & 4.0 & 3.4 \\
1   & $\perp$ & 10 & 2 & 40 & 0.30 & 0.096 & 0.028 & 0.28 & 3.7 & 5.2 \\
1   & $45^\circ$ & 8 & 2 & 60 & 0.25 & 0.078 & 0.013 & 0.35 & 4.5 & 7.1 \\
1   & $\parallel$ & 8 & 2 & 30 & 0.34 & 0.044 & 0.006 & 0.51 & 4.7 & 4.3 \\
0.2 & $\perp$ & 8 & 2 & 60 & 0.41 & 0.31 & 0.07 & 0.27 & 3.9 & 14 \\
0.2 & $\parallel$ & 8 & 2 & 60 & 0.18 & 0.035 & 0.006 & 0.38 & 4.3 & 85 \\
\bottomrule
\end{tabular*}
\tablefoot{$\beta$: upstream ratio of gas to magnetic pressure ($\infty$: no field). Field: direction of the upstream field ($\perp$: perpendicular, $\parallel$: parallel to the motion).
Zones: number of nested zones. $v_{\rm A,max}$: Alfv\'en-speed ceiling. $\dot M$: net inflow rates through $0.094R_{\rm a}$ and through the innermost sphere, $1.5r_{\rm sink}$, averaged over
$t\ge8R_{\rm a}/v$ (mean $\pm$ standard deviation between visits). $s$: outflow index, fitted over the spheres inside $0.01R_{\rm a}$. $\phi$: flux parameter at
the innermost sphere. Ceiling: mass added by the Alfv\'en-speed ceiling relative to the innermost rate. The adopted runs have fourteen zones; the hydrodynamic run has eight.
$^{a}$~Visits three times longer.}
\end{table*}

We tested how the profiles depend on the numerical choices. Averaging over $t\ge20R_{\rm a}/v$ instead of $t\ge8R_{\rm a}/v$ changes the innermost rate of the fourteen-zone runs by at most 11\% and $s$ by at most 0.01. Visits three times longer lower the innermost rate of the hydrodynamic run by 15\% and raise $s$ by 0.02. With ten zones instead of eight, the profile of the $\beta=1$ perpendicular run changes by at most 10\% and $s$ stays the same. The fourteen-zone profiles agree with their eight-zone counterparts to within 8--31\% over their common radii, with $s$ different by 0.02--0.08, and follow a power law down to $880R_{\rm s}$. The measured-field run has $s=0.35$ and delivers 2.0\% of $\dot M_{\rm HL}$ to $880R_{\rm s}$. Interpolation over the measured field distribution gives $s=0.34$ (0.32--0.38) and a rate of 2.2\% (1.2--6.0\%) at that radius. With the adopted Alfv\'en-speed ceiling, the injected mass is below 0.05\% in all but the parallel $\beta=0.2$ run, where it is 21\% of the innermost rate with fourteen zones and 2.8\% with eight. Raising the ceiling to $8v_{\rm ff}$ in two eight-zone runs changes $s$ by 0.02--0.04 and the rates inside $0.1R_{\rm a}$ by at most 13\%.

Over the nearly four decades in radius that the multi-zone simulations follow, the flux parameter stays at 3.5--5.5 and the flux does not accumulate. Appendix~\ref{app:gr} follows the flow inside $880R_{\rm s}$ in general relativity.

\section{General-relativistic simulations of the inner flow}\label{app:gr}
We solved ideal general-relativistic MHD in Cartesian Kerr--Schild coordinates around a non-spinning black hole with AthenaK. The grid covers $\pm1024r_{\rm g}$ with static refinement to $0.125r_{\rm g}$ near the excised horizon. We cap the magnetisation only where required to keep the evolution physical.

Each run starts from a fourteen-zone state at $880R_{\rm s}$ and maps the flow inward to the relativistic grid. The mapping preserves the measured rate profile, field strength, magnetisation and flux parameter at the matching radius. We ran the measured-field state and three states spanning the field uncertainty, and averaged the horizon rates after the initial transient. The flow is stationary inside about $100r_{\rm g}$, where the net inflow remains constant to within 5\% down to the horizon. Gas turns back only farther out, so the horizon rate is set by the inner solution.

The finite mapping leaves two physically motivated limits for the horizon rate. In limit A the multi-zone power law continues from $880R_{\rm s}$ to $128R_{\rm s}$ before the relativistic profile applies, giving $f=R(256/1760)^s$. In limit B the relativistic profile applies immediately below $880R_{\rm s}$, giving $f=R$. The rate follows $r^s$ to $r_{\rm k}=880R_{\rm s}f^{1/s}$ and is constant inside. At the measured field, $f=0.23$--$0.45$ and the horizon receives 0.46--0.90\% of the BHL rate, with $r_{\rm k}=13$--$90R_{\rm s}$. Interpolation over the field posterior gives medians of 0.45\% (A) and 0.86\% (B), with a 95\% range of 0.21--2.1\% and $r_{\rm k}=9$--$61R_{\rm s}$ (5--$89R_{\rm s}$).

The flux parameter at the horizon, $\phi=\Phi_{\rm H}/\sqrt{\dot M_{\rm H}r_{\rm g}^2c}$, is 6.0 at the measured field and 4.4--7.0 across the comparison runs, below the saturation range of magnetically arrested flows \citep{2011MNRAS.418L..79T}. The gas is moderately magnetised and rotates at 0.3--0.6 of the Keplerian angular momentum inside $60r_{\rm g}$, even though the upstream gas has no net angular momentum. The non-spinning runs contain no jet.

\begin{table}
\caption{General-relativistic runs.}
\label{tab:gr}
\centering
\small
\setlength{\tabcolsep}{2pt}
\begin{tabular*}{\hsize}{@{\extracolsep{\fill}}llcccccc@{}}
\toprule
$\beta$ & Field & $s$ & $\phi$ & $R$ & $\dot M_{\rm H}/\dot M_{\rm BHL}$ & $r_{\rm k}$ & $F_{27}$ \\
 & & & & & (\%) & ($R_{\rm s}$) & (nJy) \\
\midrule
0.45 & $60^\circ$ & 0.35 & 6.0 & 0.45 (0.39) & 0.46--0.90 & 13--90 & 3.3--8.4 \\
1    & $\perp$    & 0.33 & 7.0 & 0.36 (0.21) & 0.43--0.81 & 5--37  & 4.0--7.1 \\
0.2  & $\perp$    & 0.32 & 4.4 & 0.34 (0.31) & 1.3--2.4   & 4--31  & 16--20 \\
1    & $45^\circ$ & 0.38 & 4.8 & 0.38 (0.31) & 0.23--0.48 & 10--67 & 1.3--3.6 \\
\bottomrule
\end{tabular*}
\tablefoot{Averages over $t=6000$--$2\times10^4\,GM/c^3$. $s$: outflow index of the multi-zone run; $\phi$: flux
parameter at the horizon; $R$: horizon rate over the multi-zone rate at $r_{\rm b}$ (in brackets: over
$t\ge2\times10^4$); $\dot M_{\rm H}/\dot M_{\rm BHL}$: horizon rate in units of the BHL rate, limits A--B;
$r_{\rm k}$: radius inside which the rate is constant, limits A--B; $F_{27}$: 27-GHz flux of the flow of rotating
gas at the median supply, limits A--B (Appendix~\ref{app:flow}).}
\end{table}

\section{Single-zone simulations}\label{app:sz}
As an independent check of the capture rate, we repeated the calculation with Athena++ \citep{2020ApJS..249....4S} on static nested grids with a single absorbing sphere. The sink radius and Alfv\'en-speed ceiling were varied, and rates were averaged after the initial transient. The flux parameter is quoted with its Newtonian definition at the sink.

\begin{table*}
\caption{Single-zone simulations.}
\label{tab:runs}
\centering
\small
\begin{tabular*}{0.8\textwidth}{@{\extracolsep{\fill}}lccccr@{\extracolsep{0pt}\,$\pm$\,}l@{\extracolsep{\fill}}cc@{}}
\toprule
$\beta$ & Field & $r_{\rm sink}$ & $v_{\rm A,max}$ & $t_{\rm end}$ & \multicolumn{2}{c}{$\dot M(2r_{\rm sink})$} & $\phi$ & Ceiling \\
 & & ($R_{\rm a}$) & ($v_{\rm ff}$) & ($R_{\rm a}/v$) & \multicolumn{2}{c}{($\dot M_{\rm HL}$)} & & (\%) \\
\midrule
$\infty$ & -- & 0.10 & -- & 20 & 0.77 & 0.02 & -- & -- \\
$\infty$ & -- & 0.05 & -- & 20 & 0.72 & 0.02 & -- & -- \\
$\infty$ & -- & 0.03 & -- & 10 & 0.67 & 0.01 & -- & -- \\
10  & $\perp$ & 0.10 & 2 & 12 & 0.52 & 0.05 & 2.8 & 0.02 \\
1   & $\perp$ & 0.10 & 2 & 20 & 0.31 & 0.02 & 4.9 & 3.4 \\
1   & $\perp$ & 0.05 & 2 & 12 & 0.30 & 0.04 & 4.2 & 1.1 \\
0.5 & $\perp$ & 0.10 & 2 & 12 & 0.26 & 0.02 & 5.9 & 8.6 \\
0.2 & $\perp$ & 0.10 & 3 & 12 & 0.31 & 0.02 & 6.5 & 0.3 \\
1   & $\parallel$ & 0.10 & 2 & 12 & 0.44 & 0.04 & 3.4 & 0.6 \\
\bottomrule
\end{tabular*}
\tablefoot{$r_{\rm sink}$: radius of the absorbing sphere. $v_{\rm A,max}$: Alfv\'en-speed ceiling in units of the free-fall speed at $r_{\rm sink}$. $\dot M$: net inflow rate through
$2r_{\rm sink}$ averaged over $t\ge8R_{\rm a}/v$ (mean $\pm$ standard deviation in time). $\phi$: flux parameter at
$2r_{\rm sink}$. Other columns as in Table~\ref{tab:mz}.}
\end{table*}

The single-zone rate is insensitive to the sink radius and agrees between AthenaK and Athena++ to within 2\%. At the capture radius the two methods agree within the run-to-run scatter, supporting the multi-zone rates used below.

The weak dependence on upstream field strength reflects magnetic draping. In the single-zone calculations the post-shock magnetic pressure reaches a common value for $\beta\le1$, so the capture rate changes smoothly across the field range.

\section{Hot accretion flow model}\label{app:flow}
\subsection{Structure}
The flow extends from $r_{\rm circ}$ to three Schwarzschild radii with the simulated profile, $\dot M\propto r^s$ outside $r_{\rm k}$ and a constant rate inside. We start from a self-similar hot-flow solution \citep{1995ApJ...452..710N,1997ApJ...477..585M} and replace its radial structure with the shell averages of the relativistic run. The averages scale as $\rho\propto\dot M$ and $B\propto\dot M^{1/2}$ at fixed temperature and are used to $128R_{\rm s}$, with their outer mean applied farther out. We calculate rotating and non-rotating cases. The rotating case retains the viscous density, speed and temperature and uses the simulated field. The non-rotating case uses all simulated quantities.

\subsection{Electron temperature}
The electron temperature follows from an energy equation including compressive and viscous heating, Coulomb exchange, synchrotron emission, bremsstrahlung and Compton scattering. The electron-heating fraction $\delta$ is obtained from the relativistic run using published kinetic prescriptions for turbulent heating \citep{2019PNAS..116..771K} and magnetic reconnection \citep{2018MNRAS.478.5209C,2017ApJ...850...29R}. Shell-averaged values rise inward from about 0.25 to 0.6 for turbulence and are 0.16--0.29 for reconnection. We use turbulent heating for the main model and retain reconnection as a sensitivity test.

\subsection{Spectrum}
The spectrum follows from ray-traced transfer through the model flow. We interpolate a grid in $s$, $r_{\rm k}$ and the supplied $\dot m$ for both flow structures and heating prescriptions. Most 27-GHz emission forms inside $18R_{\rm s}$, within the simulated region, while the 15-$\mu$m emission forms inside $4R_{\rm s}$. Snapshot comparisons give multiplicative radio corrections of 0.76 at 27~GHz and 0.79 at 93~GHz. No fixed correction is imposed in the infrared. The emissivity, ray tracer, escape-probability spectra and radiative efficiency reproduce independent checks to within 2\%, 0.2\%, a factor of 1.5 and a factor of three, respectively.

\subsection{Dependence on the rotation of the gas}\label{app:rotdep}
The inflow rate and the field of the model come from simulations in which the gas arrives without net rotation. \citet{2024ApJ...977..200C} let magnetised gas with $\beta\sim1$
start with 90\% of the Keplerian rotation. The gas lost its coherent rotation, and rotation played little role in the inflow. In viscous flows without such braking,
the inflow rate decreases more steeply with radius, with $s=0.54$--0.65 and constant inside $10R_{\rm s}$ \citep{2012ApJ...761..129Y}; those authors quote $s=0.4$ for a magnetically
arrested flow. We computed the flux of Gaia BH27 for these laws, applied inside $r_{\rm circ}=(2$--$9)\times10^5R_{\rm s}$. The 27-GHz flux is 3.1~nJy for $s=0.35$, 1.3--1.4~nJy for
$s=0.4$ and 0.09--0.15~nJy for $s=0.54$. Our model, in which the rate is constant inside about $35R_{\rm s}$, gives 5.2~nJy. If the gas instead lost its rotation and fell as in our runs, the flux would be 0.8~nJy. The fluxes and distances for rotating gas in the text therefore
apply to the simulated inflow rate. The detection distance scales as the square root of the flux.

\subsection{Test with Sagittarius A$^*$}\label{app:sgra}
We applied the model to Sagittarius~A$^*$ with a mass of $4.3\times10^6\,M_\odot$, a distance of 8.28~kpc \citep{2022A&A...657L..12G} and a horizon rate of
$(5.2$--$9.5)\times10^{-9}\,M_\odot$~yr$^{-1}$ \citep{2022ApJ...930L..16E}. The viscosity, the ratios of field, density and temperature to the self-similar solution, the electron
heating by turbulence and the radio correction are those of Gaia BH27; no parameter was adjusted. The rate is constant inside $50R_{\rm s}$ and follows $r^{0.35}$ outside. Table~\ref{tab:sgra} compares the result with the
ALMA measurements of \citet{2019ApJ...881L...2B}. At the lower end of the range of rates, the flow of rotating gas gives the observed luminosity, the observed fluxes at 678 and 868~GHz, and twice the observed flux at 233~GHz. At the
upper end it is three to 4.5 times too bright. The flow of non-rotating gas is too faint at both ends.

\begin{table}
\caption{Model of Sagittarius A$^*$ and observations.}
\label{tab:sgra}
\centering
\small
\begin{tabular*}{\hsize}{@{\extracolsep{\fill}}lccc@{}}
\toprule
 & Rotating & Non-rotating & Observed \\
\midrule
$L$ ($10^{35}$~erg~s$^{-1}$) & 4.9--15 & 0.35--1.1 & 4--6 \\
$F$(233~GHz) (Jy) & 5.6--13 & 0.45--1.4 & 2.9 \\
$F$(678~GHz) (Jy) & 2.3--7.3 & 0.12--0.46 & 2.2 \\
$F$(868~GHz) (Jy) & 1.7--5.5 & 0.086--0.33 & 1.9 \\
\bottomrule
\end{tabular*}
\tablefoot{Ranges: horizon rates of 5.2 and $9.5\times10^{-9}\,M_\odot$~yr$^{-1}$. Observed values: \citet{2019ApJ...881L...2B}; $L$ is the luminosity of the submillimetre bump.}
\end{table}

\section{Existing limits and detection probabilities}\label{app:limits}
\subsection{Limits}
The ROSAT all-sky survey gives four photons within 2$'$ against 3.5 expected from the background, a 95\% upper limit
of $L_X(0.5$--$10~{\rm keV})<2.3\times10^{29}$~erg~s$^{-1}$ for a photon index of 2. No pointed X-ray observation covers
the field. A 100-ks Chandra observation would reach about $2\times10^{27}$~erg~s$^{-1}$. Forced photometry of the Legacy Surveys DR10
\citep{2019AJ....157..168D} and unWISE \citep{2014AJ....147..108L} images gives 3$\sigma$ limits on excess emission above the white-dwarf
photosphere in $z$ and W1--W4; a model exceeds the existing limits if its flux is above the limit in any band. A stack of four VLASS
epochs gives $13\pm64~\mu$Jy at 3~GHz. For JWST/MIRI we take the $10\sigma$ sensitivity in $10^4$~s
\citep{2015PASP..127..686G,2023PASP..135d8001R}, scale it to $5\sigma$ in 2~h, and add in quadrature a 3\% uncertainty in the subtracted photosphere;
the resulting limits are 0.40, 0.72 and 2.8~$\mu$Jy in F770W, F1500W and F2100W. For the ngVLA we take the
reference-design noise with natural weighting \citep{ngVLA_performance} at 27 and 93~GHz, 0.17 and 0.40~$\mu$Jy in
1~h, and require $5\sigma$ in either band. The limits in 100~h are 85 and 200~nJy.

In the infrared the photosphere of the white dwarf, scaled from its $z$-band flux, has 31, 7.2 and 0.67~$\mu$Jy at 2.0, 4.4 and 15~$\mu$m. The flow has 0.003, 0.025 (up to 15) and 0.23 (up to 56)~nJy, where the values in brackets are the upper ends of the 95\% ranges, against limits of 1.6, 4.6 and 320~nJy in 10~h (Appendix~\ref{app:sens}).

\subsection{Detection probabilities}
For each posterior draw of density, velocity, field and neutral capture, we rescale $R_{\rm a}$ and $r_{\rm circ}$ with velocity, propagate the simulated profile to the horizon, and compute the spectrum against each instrumental limit. The two horizon mappings in Appendix~\ref{app:gr} bracket the result. The 95\% ranges use the lower quantile of limit A and the upper quantile of limit B, while the central probabilities average the two mappings. In 100~h the resulting ngVLA detection probability spans 0.005--0.016. Table~\ref{tab:signal} gives the full results.

With electron heating by reconnection the 27-GHz flux of the simulated flow is 3.7~nJy (0.03--21~nJy), its detection probability in 100~h is $10^{-4}$, and that of a flow that keeps its captured gas is 0.71. If the captured gas did not rotate, the 27-GHz flux of Gaia BH27 would be 0.8~nJy (0.004--21~nJy) and the probability in 100~h $10^{-4}$. A tenfold lower rate at every radius lowers the 27-GHz flux 29--36 times (42--46 times without rotation). If the horizon rate is varied at the profile of the measured field, the ngVLA reaches even odds in 100~h when 8\% of the BHL rate reaches the horizon. A flow that accretes the full BHL supply emits $2\times10^{28}$~erg~s$^{-1}$ and exceeds the archival infrared limits in 35\% of the cases. MIRI detects a flow that keeps its captured gas in 2~h with a probability of 0.47. At the median supply the simulated flow lies more than 1000 times below the F1500W limit. For the black holes of Section~\ref{sec:near}, reconnection gives 32 (8--106) detections with rotation and 7 (0--30) without in 100~h.

For the distances of Section~\ref{sec:near}, each black hole is assigned its own field, neutral capture and density draw. The quoted counts bracket the two horizon mappings and the local density range.

The counts in Section~\ref{sec:near} use the speed distribution of Gaia BH27 as the reference case. For isotropic Gaussian velocities with dispersions of 25 and 50~km~s$^{-1}$ per axis, the predicted rotating/non-rotating counts are 127/40 and 34/8 in 100~h. At the distance of Gaia BH27, the corresponding density thresholds are 2.4 and 9~cm$^{-3}$.

\subsection{Accelerated electrons and jets}
Accelerated electrons hardly change the radio flux: 10\% of the electron energy in a power law of index 2.5 raises it by 8\%. They dominate the X-rays. We
injected 1.5--33\% of the electron heating as a power law of index 2.2--2.5 and let each electron radiate during the inflow or its cooling time. This gives
$L_X(0.5$--$10~{\rm keV})=5\times10^{21}$--$10^{24}$~erg~s$^{-1}$. An arrested flow that puts 3\% of $\dot Mc^2$ into accelerated electrons in its
current sheets reaches $(1$--$3)\times10^{25}$~erg~s$^{-1}$, more than 50 times below the Chandra limit.

For the horizon rate and flux of our runs, a black hole with a spin of 0.9 would launch a jet of $(4$--$7)\times10^{28}$~erg~s$^{-1}$ \citep{2011MNRAS.418L..79T}. A conical jet with a Lorentz factor of 2 and a half-opening angle of $0.1$~rad, seen from the side, has a 27-GHz flux of 0.004--0.3~nJy for electrons that hold 1--50\% of the internal energy, less than the flow.

\section{Sensitivities of current and future telescopes}\label{app:sens}
Figure~\ref{fig:spectrum} shows $5\sigma$ point-source limits for 10~h, scaled as $t^{-1/2}$. The adopted radio limits are 13, 4.7, 3.8, 5.0, 6.0 and 13~$\mu$Jy for the VLA L--Q bands, 19, 27 and 46~$\mu$Jy for ALMA at 100, 230 and 345~GHz, 0.38, 0.22, 0.25, 0.27, 0.33 and 0.63~$\mu$Jy for the ngVLA bands, and 4.3, 3.2 and 3.0~$\mu$Jy for SKA-Mid bands 2, 5a and 5b \citep{NRAO_VLA_OSS,ALMA_ASC_C13,2023pcsf.conf..304C,ngVLA_performance,SKAO_TEL_0000818,2019arXiv191212699B}. The ALMA Wideband Sensitivity Upgrade is represented by dividing the present limits by $\sqrt6$.

The infrared limits are 1.6 and 4.6~nJy for NIRCam F200W and F444W, 0.068, 0.32 and 1.3~$\mu$Jy for MIRI F770W, F1500W and F2100W, 0.15, 1.2, 7.9 and 9.5~$\mu$Jy for ELT/METIS, 9.3, 4.1 and 5.9~nJy for ELT/MICADO, and 0.064~$\mu$Jy for Roman F213 \citep{2023PASP..135b8001R,JDox_MIRI_sensitivity,2023PASP..135d8001R,2021Msngr.182...22B,2021Msngr.182...17D,Roman_WFI_performance}. At 1.25~GHz FAST is limited by confusion in its 2.9$'$ beam to about 7~mJy at $5\sigma$ \citep{2023ApJ...954..139L}. The X-ray limits are $10^{-15}$~erg~s$^{-1}$~cm$^{-2}$ for Chandra in 100~ks, $2.4\times10^{-17}$ for NewAthena in 450~ks, and $6\times10^{-20}$ for Lynx in 4~Ms \citep{2016SPIE.9905E..2BR,2019lxro.rept.....V}. Near-infrared limits assume that the white dwarf is spatially resolved; for MIRI and Roman, photosphere subtraction sets the floor. The flow is far below the FAST confusion limit.

Across the Appendix, the dominant spread in the prediction comes from the AU-scale gas structure, the angular momentum of the captured gas and the mapping from $880R_{\rm s}$ to the horizon. The numerical profiles, field interpolation and radiative transfer checks are stable at the level required by the quoted ranges.

\bibliographystyle{aasjournal}
\bibliography{refs}

\end{document}